\documentclass[journal,twocolumn,10pt]{IEEEtran}
\usepackage{textcomp}
\usepackage{stfloats}
\usepackage{url}
\usepackage{graphicx}
\usepackage{cite}
\usepackage{array}
\usepackage{xcolor}
\usepackage{tabularx}
\usepackage{booktabs}
\usepackage{placeins}

\graphicspath{{figures/}}
\makeatletter
\newcommand{\bibalias}[1]{%
  \@namedef{b@#1}{\theenumiv}%
  \protected@write\@auxout{}{\string\bibcite{#1}{\theenumiv}}%
}
\makeatother

\begin{document}
\title{Task-Driven Collaborative Inference for Remote Sensing Foundation Models in LEO Satellite Networks}

\author{Wenyu~Liang, Zesong~Fei,~\IEEEmembership{Senior~Member,~IEEE},
Xinyi~Wang,~\IEEEmembership{Member,~IEEE},
Peng~Liu, and Zhong~Zheng,~\IEEEmembership{Member,~IEEE}%

\thanks{Wenyu Liang, Zesong Fei, Xinyi Wang, Peng Liu, and Zhong Zheng are with the School of Information and Electronics, Beijing Institute of Technology, Beijing 100081, China (e-mail: 13360736036@163.com, feizesong@bit.edu.cn, wangxinyi@bit.edu.cn, bit\_peng\_liu@163.com, zhong.zheng@bit.edu.cn).}%
}
\maketitle

\begin{abstract}
Remote sensing foundation models offer new opportunities for intelligent Earth observation, yet their substantial computing and communication demands pose challenges to timely inference in low-Earth-orbit (LEO) satellite networks. In this article, we present a task-driven collaborative inference (TDCI) framework that exploits distributed computing resources across multiple satellites. By exploiting redundancy in intermediate representations, the framework adapts the degree of token merging to task-specific accuracy requirements, thereby reducing computational workloads and intermediate feature sizes. To leverage this flexibility, we further develop a distributed hierarchical reinforcement learning approach that jointly determines model partitioning and routing according to task-dependent resource demands and time-varying network conditions.
 A case study using SatMAE demonstrates that reducing the patch-token count by 50\% incurs a classification accuracy loss of approximately one percentage point. At the highest evaluated task generation rate, the proposed approach improves task success rates by 9--33\% and reduces average inference latency by 22\%--34\% relative to three representative baselines. These results highlight the benefits of coordinating information reduction, model execution, and network resource allocation according to task requirements.
\end{abstract}

\section{Introduction}

\IEEEPARstart{F}{oundation} models are transforming remote sensing into supporting a wide range of Earth observation tasks through large-scale pretraining and adaptation to downstream applications~\cite{cong2022satmae, szwarcman2026prithvi}. Deploying these models on low-Earth-orbit (LEO) satellites enables remote sensing imagery to be processed directly in orbit, reducing reliance on satellite-to-ground data transmission. However, their substantial computing and memory requirements pose significant challenges to resource-constrained satellite networks.

\begin{figure}[!t]
\centering
\includegraphics[width=\columnwidth]{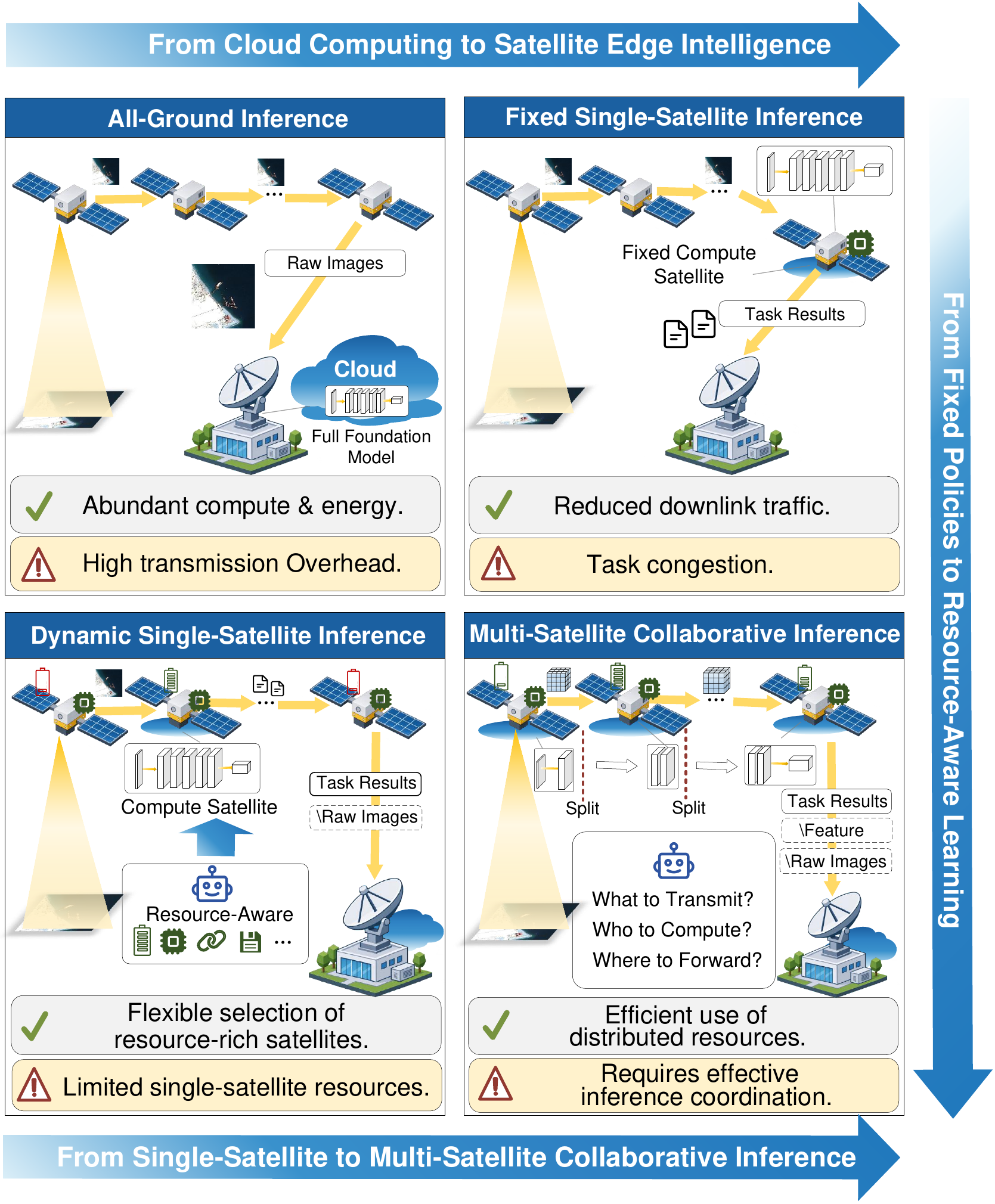}
\caption{Comparison of inference strategies for remote sensing in satellite--ground networks.}
\label{fig:inference_paradigms}
\vspace{-8pt}  
\end{figure}

Fig.~\ref{fig:inference_paradigms} illustrates four inference strategies for satellite--ground networks. Cloud-centric all-ground inference requires transmitting raw imagery to terrestrial servers, potentially introducing considerable delays under limited downlink capacity and intermittent ground connectivity. Fixed single-satellite inference reduces downlink traffic by transmitting compact predictions, but may lead to task congestion at the designated satellite, while dynamic single-satellite inference provides additional flexibility in selecting resource-rich satellites as execution sites~\cite{xu2026computing}. Nevertheless, the computational demands of foundation model inference may exceed the capabilities of an individual satellite, particularly under stringent energy constraints and concurrent task arrivals.

Collaborative inference addresses individual resource limitations by distributing model execution across interconnected computing nodes. In satellite--ground networks, model partitioning and resource allocation can be jointly optimized to reduce inference latency~\cite{liang2026jointdnnpartitioningresource}. Extending collaborative inference to multiple satellites enables consecutive model stages to be executed across the constellation, with intermediate features exchanged over inter-satellite links (ISLs)~\cite{wu2026distributed}. However, unlike conventional deep neural networks (DNNs) with progressive feature downsampling~\cite{liang2026jointdnnpartitioningresource}, standard vision transformer (ViT)-based foundation models lack natural bottleneck layers. The full token sequence at a partitioning point may even be larger than the original input image.

To mitigate this overhead, task-driven processing further enables the amount of information processed and transmitted to be adapted to application requirements and available resources~\cite{zhang2026inorbitcomputingremotesensing}. For remote sensing foundation models with a ViT backbone~\cite{cong2022satmae, szwarcman2026prithvi}, token reduction can be achieved by merging tokens based on feature similarity~\cite{bolya2023tome} or selectively retaining tokens that carry task-relevant semantic information~\cite{bergner2025token}, thereby reducing both computational workloads and intermediate feature sizes. As different remote sensing tasks exhibit varying sensitivity to information loss, the degree of token reduction can be adapted to task-specific accuracy requirements, thereby balancing inference accuracy against computation and communication costs.

However, token reduction, model partitioning, and routing are inherently coupled in multi-satellite collaborative inference. Token reduction alters the computational workloads of subsequent model stages and the volume of intermediate features to be transmitted, thereby influencing the selection of model partitioning points and execution nodes. Meanwhile, time-varying network connectivity and resource contention among concurrent tasks further complicate these decisions. Despite recent advances in distributed onboard inference~\cite{wu2026distributed} and decentralized satellite routing~\cite{lozano2025routing}, how to jointly coordinate intermediate representations, model execution, and routing according to diverse task requirements remains an open challenge.

In this article, we present a task-driven collaborative inference (TDCI) framework for remote sensing foundation models in LEO satellite networks. We first introduce a three-layer architecture that establishes the interactions among task requirements, model characteristics, and network resources, and identify the key challenges in multi-satellite collaborative inference. We then develop a distributed hierarchical reinforcement learning approach that integrates task-driven token merging with adaptive model partitioning and routing under dynamic network conditions. A case study using SatMAE demonstrates the benefits of the proposed framework in improving task completion rates and reducing end-to-end inference latency. Finally, we discuss open challenges and future research directions for distributed foundation model inference in LEO satellite networks.

\section{Task-Driven Collaborative Inference in LEO Satellite Networks}

\subsection{Network Architecture}

We consider a LEO satellite edge network consisting of multiple satellites interconnected through ISLs and connected to multiple geographically distributed ground stations through radio frequency (RF) links. Each satellite possesses onboard sensing, computing, and storage capabilities, while ground stations (GSs) provide additional computing resources and access to terrestrial infrastructure. The satellite network exhibits both spatial and temporal heterogeneity. Satellites differ in computing capabilities, storage capacities, and available energy budgets, while orbital motion continuously changes network connectivity and ground contact opportunities~\cite{ma2024leowild}. Moreover, concurrent inference tasks compete for limited computing and communication resources, resulting in dynamic variations in computational workloads, queue backlogs, and available link capacity.

\begin{figure*}[t]
\centering
\includegraphics[width=0.92\textwidth]{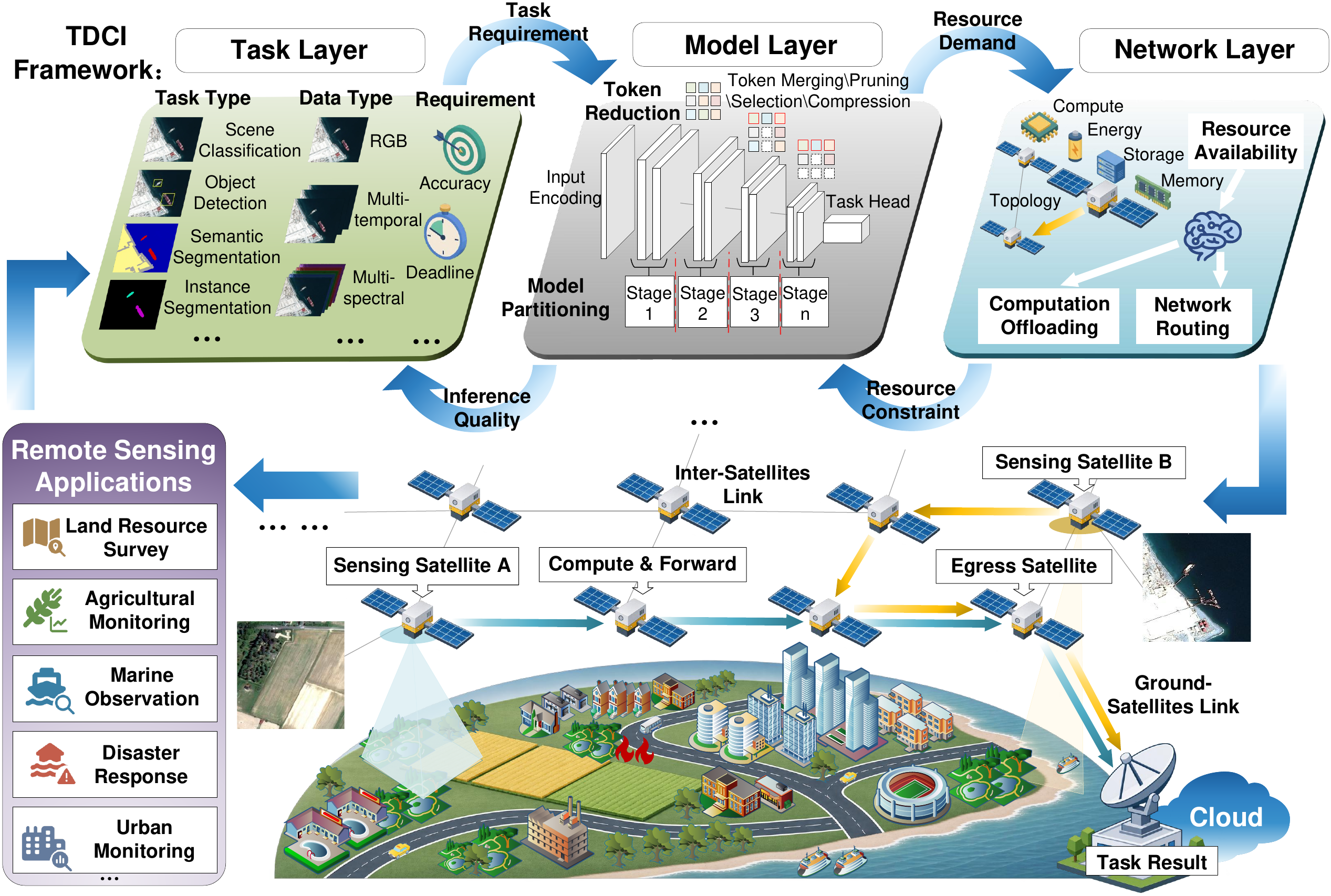}
\vspace{-10pt}  
\caption{Network architecture and three-layer TDCI framework for remote sensing foundation models.}
\label{fig:integrated_td_ci}
\vspace{-8pt}  
\end{figure*}

Fig.~\ref{fig:integrated_td_ci} illustrates the multi-satellite collaborative inference architecture. A source satellite acquires remote sensing imagery and may execute the initial model stages before forwarding intermediate features over ISLs. Intermediate satellites either execute subsequent model stages or relay the received features to other satellites. A satellite with an available satellite-to-ground link delivers the final prediction or intermediate features to a GS for further inference. These roles are task-dependent, allowing a satellite to perform computation for one task while forwarding data for another.

\subsection{A Three-Layer Framework for Collaborative Inference}

Remote sensing foundation models provide a shared backbone that can be adapted to diverse downstream tasks~\cite{szwarcman2026prithvi}. Although these tasks may share model components, they differ in their information requirements and latency constraints. As illustrated in Fig.~\ref{fig:integrated_td_ci}, the TDCI framework translates these requirements into model execution and network scheduling decisions through three interacting layers.

\emph{Task layer:} The task layer specifies task attributes and requirements, such as the task type, prediction accuracy requirement, and delivery deadline. The accuracy requirement determines the acceptable degree of information loss during inference, while the deadline limits the time available for computation and data transmission.

\emph{Model layer:} The model layer identifies candidate partitioning points according to the model architecture and dependencies between model components. For ViT-based models, token reduction exploits token similarity and importance to reduce redundancy while retaining task-relevant information. Each configuration is characterized by its prediction accuracy, computational workload at individual model stages, and intermediate feature sizes at partitioning points.

\emph{Network layer:} The network layer determines where model stages are executed and how intermediate features are forwarded. Based on the resource demands of individual model stages, each satellite selects local computation or forwarding actions according to the satellite network topology and the computing resources, residual energy, queue backlogs, and link conditions of itself and its neighboring satellites.

The three layers interact through task requirements and resource availability. The information required by a task determines how much redundancy can be removed at the model layer, which in turn shapes the computational workloads and communication demands imposed on the network. Conversely, variations in node and link resources at the network layer call for adaptive model partitioning at the model layer to meet the task deadline. For example, a task requiring fine spatial detail may favor a conservative token reduction configuration. The resulting computational workloads and intermediate feature sizes then guide the network layer in selecting execution sites and forwarding paths that can meet the task deadline.

\subsection{Remote Sensing Applications}

Different remote sensing applications impose distinct requirements on information preservation, computation, and data delivery.

\emph{Disaster response.} Rapid identification of disaster-affected regions can exploit compact scene-level representations to generate timely alerts. Detailed flood mapping requires finer spatial information to delineate affected areas, favoring more conservative token reduction.

\emph{Agricultural monitoring.} Individual assessments of crop conditions can be performed onboard using a single observation. Tracking crop growth over time requires joint processing of observations from multiple orbital passes~\cite{szwarcman2026prithvi}, introducing additional requirements for feature storage, temporal alignment, and aggregation.

\emph{Land use and change detection.} Regional land-use mapping can aggregate predictions from independently processed image tiles. Change detection requires comparing corresponding locations across observations acquired at different times, making spatial correspondence and the delivery of related features to a common execution site important considerations in collaborative inference.

\section{Practical Challenges in Task-Driven Collaborative Inference}

The TDCI framework introduces flexibility in determining how much information to retain, where to execute model stages, and how to deliver intermediate features. Exploiting this flexibility requires coordination across the task, model, and network layers. Such coordination becomes particularly challenging in LEO satellite networks, where computing resources are unevenly distributed, connectivity changes with orbital motion, and multiple inference tasks compete for limited resources.

\subsection{Task-Driven Token Reduction and Model Partitioning}

Token reduction provides an additional degree of freedom in distributing foundation model inference across satellites. By shortening the token sequence, token merging reduces the computational workload of subsequent attention and feed-forward operations and the volume of intermediate features exchanged between satellites~\cite{bolya2023tome}. However, aggressive token reduction may discard information essential to downstream tasks, leading to varying degrees of accuracy degradation.

The choice of token reduction ratio also affects how a model can be partitioned. For example, a satellite with limited computing resources may be able to execute only a few Transformer blocks when processing the full token sequence. With fewer tokens, the same satellite may execute additional blocks within its energy budget, potentially changing the preferred partitioning point and reducing subsequent feature transmission costs. Moreover, applying token reduction at an earlier stage can benefit more subsequent computations but may compromise the extraction of informative features.

Determining an appropriate token reduction strategy therefore requires an understanding of how prediction accuracy, computational workloads, and intermediate feature sizes evolve across model stages. These characteristics must be considered together with task-specific accuracy requirements and deadlines when distributing model execution across satellites.

\subsection{Joint Computation Offloading and Routing over Dynamic Networks}

Computation offloading and routing are inherently coupled in multi-satellite collaborative inference. Model partitioning determines the computational workload assigned to each satellite and the volume of intermediate features transmitted over subsequent links, while routing determines which satellites can participate in inference and the communication costs of reaching them. Fine-grained model partitioning provides greater flexibility in exploiting distributed computing resources but may incur more frequent inter-satellite feature transfers. Conversely, coarse-grained partitioning concentrates computational workloads on fewer satellites, potentially exceeding their computing or energy budgets.

These interactions are further complicated by the dynamics of LEO satellite networks. Orbital motion changes inter-satellite connectivity and ground contact opportunities, while dynamically arriving tasks alter resource availability and queue backlogs along the inference path. Consequently, a computation offloading and routing strategy that is initially favorable may become inefficient or even infeasible as inference progresses. Joint scheduling must therefore adapt model partitioning and forwarding decisions to evolving network conditions while accounting for the remaining inference workload, task deadline, and energy budgets of participating satellites.

\subsection{Distributed Coordination with Limited Network Information}

Efficient coordination  across a large satellite constellation requires timely information about network topology, link conditions, computing resources, and inference workloads. A centralized controller could collect global network information to jointly determine computation offloading and routing decisions, but continuously collecting and distributing such information incurs substantial signaling and coordination overhead, particularly in large constellations. Although orbital motion is largely predictable, resource availability and queue backlogs can change rapidly with task arrivals, making scheduling decisions based on outdated information less effective.

Distributed scheduling allows each satellite to make decisions using locally available information and limited exchanges with neighboring satellites~\cite{lozano2025routing}. The difficulty lies in assessing the consequences of local decisions over the remaining inference path. For example, forwarding a task to a lightly loaded neighbor may eventually lead to a congested egress satellite, while executing additional model stages locally may reduce the communication burden on downstream nodes. Effective distributed coordination therefore requires local observations that capture relevant neighborhood conditions and scheduling policies that account for the longer term consequences of individual actions.

\subsection{Resource Contention among Concurrent Inference Tasks}

When multiple inference tasks are executed concurrently, their computation and forwarding decisions influence one another through shared network resources. Satellites with high computing capacity may attract tasks from multiple sensing sources, while those with favorable ground contact opportunities may become common destinations for intermediate features or inference results. The resulting concentration of workloads can create processing and transmission bottlenecks even when sufficient resources are available elsewhere in the constellation.

Task heterogeneity further complicates resource allocation. A task with a stringent accuracy requirement may need to retain more tokens, increasing its demand for computing and communication resources. Meanwhile, a task approaching its deadline may have little tolerance for additional queuing delays. Allocating resources to one task consequently affects the execution and delivery opportunities available to others.

As tasks progress through the network, these interactions continuously reshape the distribution of workloads and available resources. Scheduling decisions must therefore adapt to evolving resource contention while accounting for the diverse requirements of concurrent tasks. These considerations motivate the distributed learning approach presented in the next section.

\section{Distributed Learning for Task-Driven Collaborative Inference}
\label{sec:dg_hddqn}

\begin{figure}[!t]
\centering
\includegraphics[width=\columnwidth]{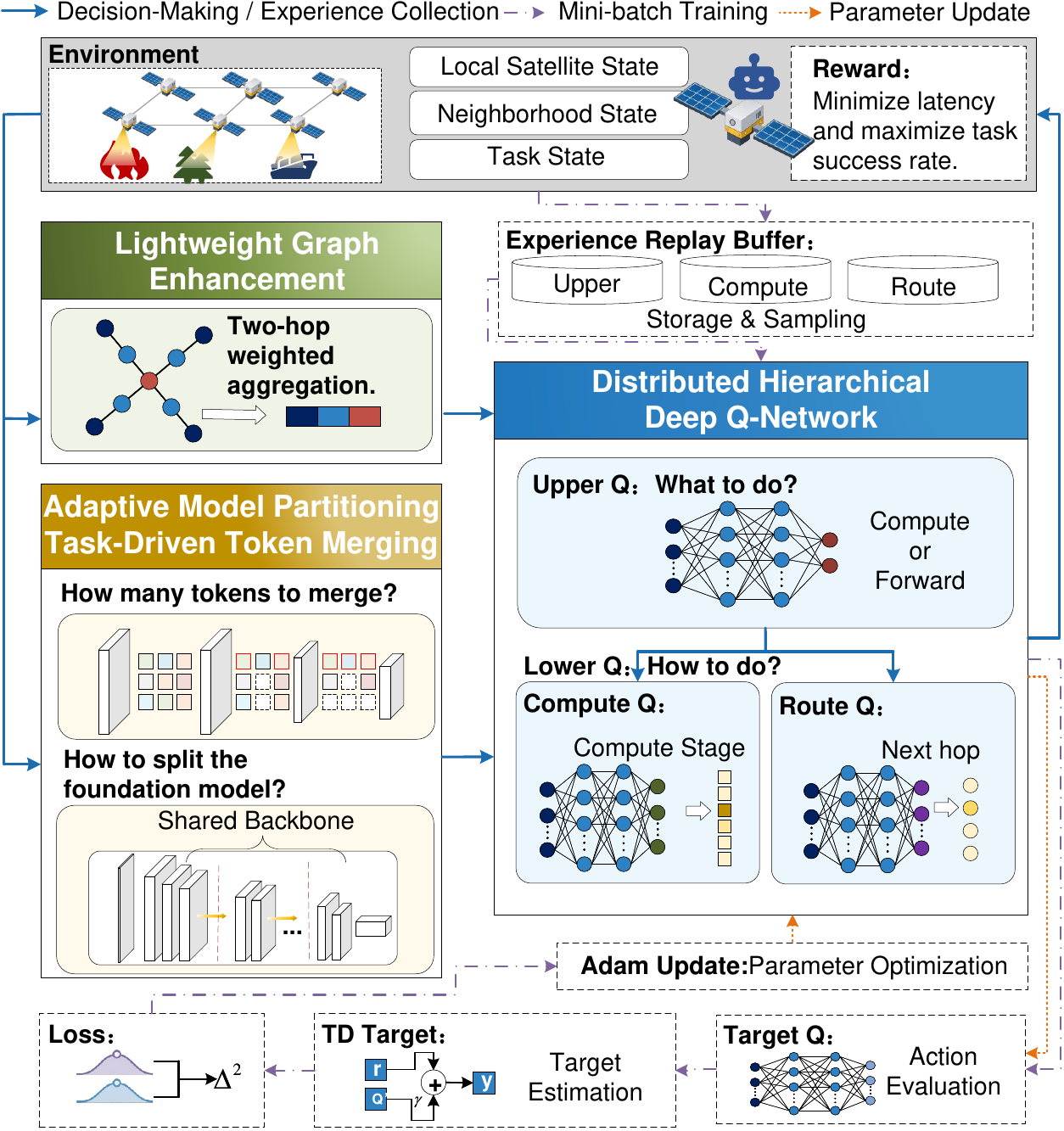}
\vspace{-10pt}  
\caption{Architecture of the proposed DG-HDDQN scheduler for task-driven collaborative inference.}
\label{fig:framework}
\vspace{-8pt}  
\end{figure}

To address these challenges, we develop a distributed graph-enhanced hierarchical Double Deep Q-Network (DG-HDDQN) scheduler within the TDCI framework. As illustrated in Fig.~\ref{fig:framework}, task-driven token merging determines the computation and communication costs of model execution, while a hierarchical learning architecture coordinates model partitioning and routing based on local and neighborhood resource information. A shared scheduling policy enables distributed execution across satellites under dynamic network conditions.

\subsection{Adaptive Model Partitioning with Task-Driven Token Merging}

For a given foundation model, we first determine where to
perform token merging based on its architecture. Within the ViT backbone, we insert a token merging module between the self-attention and feed-forward sublayers of each Transformer block. The module identifies redundant patch tokens, such as those representing homogeneous ocean regions, based on the cosine similarity between attention keys and combines their features through weighted averaging, progressively shortening the token sequence~\cite{bolya2023tome}. We then characterize the relationship between token merging, prediction accuracy, and resource consumption. Different token merging configurations are evaluated in terms of prediction accuracy, computational workload at each model stage, and intermediate feature sizes at candidate partitioning points. For ViT-based foundation models, partitioning points are placed between consecutive Transformer blocks to preserve their internal computational dependencies and avoid transferring intermediate activations within a block.

Upon task arrival, a token merging configuration is selected according to the task's accuracy requirement. The resulting computation and communication cost profiles allow each satellite to estimate the resources required to execute different numbers of consecutive model stages or forward the current representation. Model partitioning decisions can thus adapt to both task-specific resource demands and changing network conditions as inference progresses.

\subsection{Graph-Enhanced Hierarchical Scheduling}

At each decision instant, a satellite constructs an observation comprising its available computing resources, queue backlogs, residual energy, and the current task's inference progress, destination, and remaining time before the deadline. Neighboring satellites exchange resource and workload information, which is combined through graph-based weighted aggregation over two-hop neighborhoods. This allows each satellite to identify potential downstream bottlenecks without requiring global network information.

The proposed scheduler decomposes the joint computation and routing decision into two levels. The upper-level Q-network selects between local computation and forwarding. For local computation, a lower-level Q-network determines the last model stage to be executed on the current satellite. For forwarding, another lower-level Q-network selects the next-hop satellite. Infeasible actions are excluded through action masking, and a task is dropped if no feasible action remains.

The reward function encourages timely task completion while penalizing computation and transmission delays and task loss. The hierarchical Q-networks are trained using Double DQN~\cite{vanhasselt2016double} to mitigate action-value overestimation and improve learning stability.

\subsection{Shared-Policy Training and Distributed Execution}

During training, interaction experiences collected across satellites are used to learn a shared scheduling policy. Differences in satellite computing capabilities, energy availability, network connectivity, and task workloads expose the policy to diverse operating conditions and allow satellites to share their scheduling experience.

Once trained, the policy is deployed on individual satellites for distributed execution. As concurrent tasks consume computing and communication resources, changes in queue backlogs and residual energy are reflected in subsequent local observations and neighborhood information exchanges. Therefore, each satellite can  independently adjust its computation and forwarding decisions throughout inference without requiring continuous network-wide state synchronization or centralized scheduling.

\section{Case Study: Collaborative Inference with SatMAE}
\label{sec:case_study}

\begin{table*}[!t]
\caption{Comparison of Collaborative Inference Strategies}
\label{tab:case_methods}
\centering
\footnotesize
\setlength{\tabcolsep}{6pt}
\renewcommand{\arraystretch}{1.2}
\begin{tabularx}{\textwidth}{@{}lcccc>{\raggedright\arraybackslash}X@{}}
\toprule
\textbf{Method} & \shortstack{\textbf{Task-Driven}\\\textbf{Token Merging}} & \shortstack{\textbf{Multi-Satellite}\\\textbf{Partitioning}} & \shortstack{\textbf{Learned}\\\textbf{Routing}} & \shortstack{\textbf{Hierarchical}\\\textbf{Scheduling}} & \textbf{Main Characteristics} \\
\midrule
\textbf{DG-HDDQN} & Yes & Yes & Yes & Yes & Joint model partitioning and routing with task-driven token merging \\
DG-HDDQN-NF & No & Yes & Yes & Yes & Collaborative inference with full-token representations \\
B-HDDQN & Yes & No & Yes & Yes & Whole-model execution with hierarchical scheduling \\
SPC-DDQN & Yes & Yes & No & No & Adaptive model partitioning along the shortest path \\
\bottomrule
\end{tabularx}
\vspace{-8pt}  
\end{table*}

We evaluate the proposed TDCI framework through a case study of remote sensing image classification using SatMAE. The case study combines experimentally measured classification accuracy, analytical computation and communication costs, and network simulations to investigate how task-driven token merging, model partitioning, and routing jointly affect inference performance.

\subsection{Scenario and Model Setup}

We consider a LEO constellation comprising 288 satellites distributed across 12 orbital planes, with 24 satellites per plane, an orbital altitude of 500 km, and an inclination of 60°. Satellites communicate with one another via laser ISLs and with 11 geographically distributed GSs via Ka-band downlinks, with bandwidths of 1.866 GHz and 80 MHz, respectively. Both link types experience path loss, with additional atmospheric attenuation and Rician fading on the downlinks. Remote sensing tasks are generated at multiple sensing satellites and delivered to designated egress satellites with ground connectivity. Inter-satellite connectivity varies with orbital motion, and concurrent tasks share onboard computing resources and communication links.

In the reference configuration, satellite computing capacities range from 60 to 180 GFLOP/s, with an energy budget of 6 J per satellite per one-second time slot. Each active sensing satellite generates 0.8 tasks per second on average. Each task has a deadline of 2 s and an allowable accuracy loss uniformly distributed between 0 and 4 percentage points relative to the full-token model.

For image classification, we adopt a fine-tuned ViT-L-based SatMAE model~\cite{cong2022satmae}, partitioned into six consecutive stages. Different token merging configurations are evaluated on 53,041 RGB validation images from the Functional Map of the World (fMoW) dataset~\cite{christie2018functional}. For each configuration, we characterize the classification accuracy, the number of floating-point operations (FLOPs) required by individual model stages, and the size of intermediate features represented in 32-bit floating-point (FP32) format. These measurements and analytical cost profiles are subsequently incorporated into the network simulations.

We evaluate inference performance using two metrics. The task success rate is defined as the fraction of resolved tasks delivered within their deadlines, where resolved tasks include both delivered and lost tasks. The average end-to-end inference latency is calculated over delivered tasks.

\subsection{Baseline Schemes}

Table~\ref{tab:case_methods} summarizes the proposed scheduler and three baseline schemes. Three representative baselines are particularly relevant to understanding the contributions of individual components of the TDCI framework.

\emph{DG-HDDQN-NF} is a separately trained counterpart of the proposed scheduler that retains the full token sequence, allowing us to evaluate the benefits of task-driven token merging.

\emph{Binary Hierarchical Double DQN (B-HDDQN)} retains hierarchical scheduling and learned routing but executes the entire model on a single satellite whenever onboard computation is selected. It serves as a reference for evaluating the benefits of multi-satellite model partitioning.

\emph{Shortest-Path Compute Double DQN (SPC-DDQN)} adaptively selects model partitioning points along a predetermined shortest path subject to link availability. It provides a reference for assessing the benefits of jointly determining computation offloading and routing.

\begin{figure}[!t]
\centering
\includegraphics[width=\columnwidth]{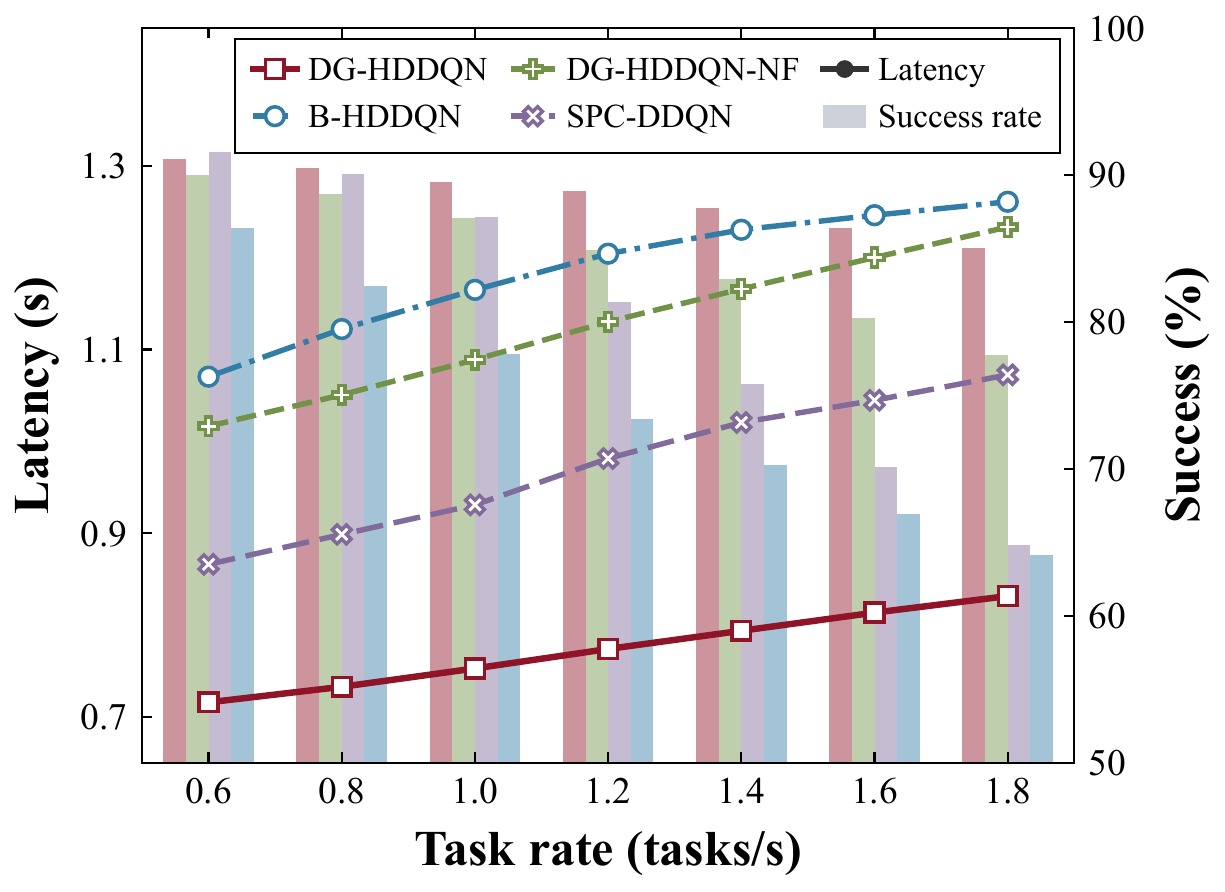}
\vspace{-10pt}  
\caption{Task latency and success rate under varying inference workloads.}
\label{fig:case_routes_sweeps}
\vspace{-8pt}  
\end{figure}

\begin{figure}[!t]
\centering
\includegraphics[width=0.88\columnwidth]{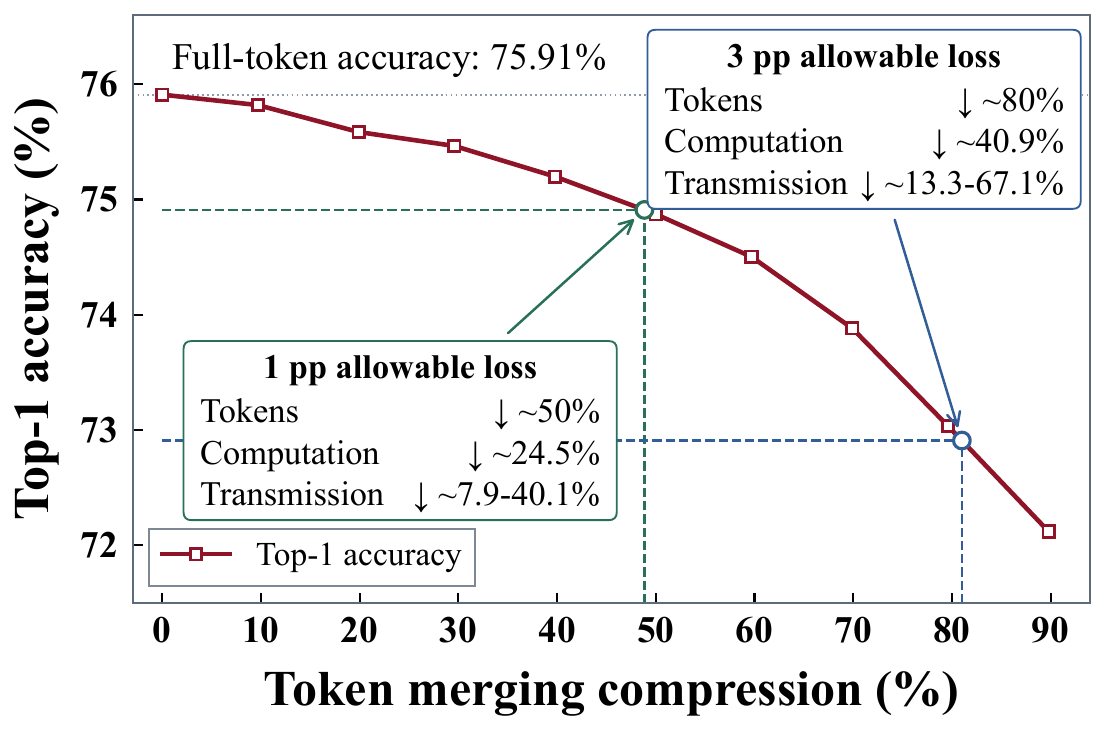}
\caption{Impact of token merging~\cite{bolya2023tome} on SatMAE~\cite{cong2022satmae} classification accuracy over the fMoW validation dataset~\cite{christie2018functional}.}
\vspace{-10pt}  
\label{fig:case_merging}
\end{figure}

\subsection{Performance Evaluation and Discussion}

Fig.~\ref{fig:case_routes_sweeps} compares the task success rates of DG-HDDQN and three representative baselines as the task generation rate per active sensing satellite increases from 0.6 to 1.8 tasks/s. At relatively low workloads, DG-HDDQN and SPC-DDQN achieve comparable task success rates of approximately 91\%. As the task generation rate triples, the success rate of SPC-DDQN decreases by approximately 27 percentage points, whereas that of DG-HDDQN decreases by only 6 percentage points. At 1.8 tasks/s, DG-HDDQN maintains a task success rate of approximately 85\%, compared with 78\%, 64\%, and 65\% for DG-HDDQN-NF, B-HDDQN, and SPC-DDQN, respectively. In terms of inference latency, simulation results further show that DG-HDDQN reduces the average latency by 22\%--34\% relative to these three baselines at the highest evaluated workload. These results highlight the benefits of jointly adapting inference workloads and execution paths under increasing resource contention.

Fig.~\ref{fig:case_merging} illustrates the impact of token merging on SatMAE classification accuracy over the fMoW validation dataset. The token reduction ratio represents the percentage decrease in the final patch-token count relative to the full-token model, which achieves a top-1 classification accuracy of approximately 75.9\%. Reducing the token count by 50\% incurs an accuracy loss of approximately one percentage point. At this operating point, whole-model FLOPs decrease by approximately 24.5\%, while the intermediate feature transmission volume decreases by approximately 7.9\%--40.1\% across candidate split points. However, the loss increases to approximately 3.8 percentage points at a reduction ratio of 90\%. This nonlinear relationship allows tasks with different accuracy requirements to exploit varying degrees of redundancy in intermediate representations.

The benefits of model partitioning also depend on the flexibility of routing. Under the reference configuration, DG-HDDQN and SPC-DDQN achieve similar task success rates of approximately 90\%, while DG-HDDQN reduces the average inference latency from 0.90 to 0.73 s. As the workload increases, the performance gap in task success rate widens considerably, as shown in Fig.~\ref{fig:case_routes_sweeps}. These results suggest that the ability to access computing resources beyond the shortest paths becomes increasingly important as concurrent inference tasks compete for shared resources.

\section{Open Challenges and Future Research Directions}

Extending task-driven collaborative inference to a broader range of foundation models and applications introduces additional challenges associated with large model footprints, high-dimensional intermediate representations, persistent inference states, and heterogeneous satellite observations.

\subsection{Foundation Model Placement and Migration}

Larger foundation models typically impose substantial parameter storage and memory requirements, potentially preventing full-model deployment on individual resource-constrained satellites~\cite{zheng2025edgellm}. Distributing model stages across multiple satellites alleviates onboard storage constraints but introduces dependencies between model placement and inference scheduling. A satellite with sufficient computing resources can participate in inference only if the required model parameters are locally available or can be retrieved within the task deadline.

The predictable orbital motion of LEO satellites provides opportunities to proactively deploy and migrate model components according to anticipated connectivity and regional service demands. An important research direction is to coordinate long-term model placement with short-term inference scheduling while balancing the communication and energy costs of parameter migration against the expected benefits of improved inference performance.

\subsection{Communication-Efficient Intermediate Representations}

Intermediate representations of foundation models may contain substantial information redundancy, yet their transmission across multiple satellites may still consume considerable bandwidth even after token reduction. The sensitivity of inference accuracy to representation compression also varies across model stages and downstream tasks.

Beyond token merging, adaptive quantization, feature sparsification, and learned feature compression offer additional opportunities to reduce communication overhead. Jointly determining model partitioning points, token retention ratios, and representation precision according to task requirements and time-varying link conditions could further improve communication efficiency. Characterizing how information loss accumulates across successive compression and inference stages remains an important research problem.

\subsection{Inference-State Management and Service Continuity}

Generative foundation models introduce persistent inference states that must be maintained across successive decoding steps. For example, autoregressive language models cache previously computed attention keys and values to accelerate subsequent token generation, resulting in growing memory demands as the sequence length increases~\cite{kwon2023pagedattention}. Such requirements are particularly relevant to emerging remote sensing applications involving image captioning, visual question answering, and interactive scene interpretation.

When inference spans multiple satellites, changes in connectivity or resource availability may necessitate the migration of ongoing tasks together with their inference states. Efficient state placement, incremental state transfer, and lightweight checkpointing require further investigation to minimize service interruptions and avoid excessive recomputation during satellite handovers.

\subsection{Collaborative Foundation Model Adaptation}

Satellites operating across different geographical regions and orbital planes encounter diverse observation conditions, including seasonal variations, changing illumination, and heterogeneous land cover. Such variations may degrade the performance of pretrained foundation models, creating a need for continual adaptation to evolving observation environments.

Federated learning enables satellites to collaboratively update models without transferring large volumes of raw observations~\cite{matthiesen2024satfl}. However, exchanging full foundation model parameters can impose substantial communication and energy costs. Parameter-efficient fine-tuning, selective synchronization of model components, and cross-node knowledge distillation offer promising alternatives. A further challenge lies in coordinating model adaptation with ongoing inference tasks, which compete for the same onboard computing resources, communication bandwidth, and energy supply.

\section{Conclusion}

In this article, we presented a TDCI framework for remote sensing foundation models in LEO satellite networks. The framework exploits task-specific accuracy requirements to guide token merging and coordinates model partitioning and routing through distributed hierarchical learning. The case study demonstrated that exploiting redundancy in intermediate representations can substantially reduce resource demands with limited accuracy degradation. It also revealed that the benefits of jointly adapting computation offloading and routing become increasingly pronounced as concurrent inference tasks compete for shared resources. Extending collaborative inference to larger and more diverse foundation models requires further research in model placement, intermediate representation compression, inference state management, and collaborative model adaptation.

\bibliographystyle{IEEEtran}
\bibliography{bib/bibfile}

@inproceedings{cong2022satmae,
  author = {Cong, Yezhen and others},
  title = {{SatMAE: Pre-training Transformers for Temporal and Multi-Spectral Satellite Imagery}},
  booktitle = {Adv. Neural Inf. Process. Syst. (NeurIPS)},
  volume = {35},
  pages = {197--211},
  year = {2022}
}

@article{szwarcman2026prithvi,
  author = {Szwarcman, Daniela and others},
  title = {{Prithvi-EO-2.0: A Versatile Multitemporal Foundation Model for Earth Observation Applications}},
  journal = {IEEE Trans. Geosci. Remote Sens.},
  volume = {64},
  pages = {1--20},
  year = {2026},
  note = {Art. no. 4400120},
  doi = {10.1109/TGRS.2025.3642610}
}

@article{xu2026computing,
  author = {Xu, Liufei and Luo, Zhiyong},
  title = {{Computing-Oriented Routing for LEO Satellite Network: A Node-Edge Enhanced GraphSAGE and DRL Approach}},
  journal = {IEEE Trans. Vehic. Tech.},
  volume = {75},
  number = {10},
  pages = {24682--24697},
  year = {2026},
  doi = {10.1109/TVT.2026.3697836}
}

@misc{liang2026jointdnnpartitioningresource,
  author = {Liang, Wenyu and others},
  title = {{Joint DNN Partitioning and Resource Allocation for Satellite-Terrestrial Collaborative Inference Systems}},
  howpublished = {arXiv:2609.34543},
  year = {2026},
  eprint = {2609.34543},
  archivePrefix = {arXiv},
  primaryClass = {eess.SP},
  url = {https://arxiv.org/abs/2609.34543},
  note = {{Accessed} on Dec. 16, 2026}
}

@article{wu2026distributed,
  author = {Wu, Changhao and Guo, Chongbin and Yin, Zengshan},
  title = {{A Distributed-Computing Architecture for Enabling In-Orbit Satellite Adaptation to Evolving AI Models}},
  journal = {IEEE Internet Things J.},
  volume = {13},
  number = {2},
  pages = {3513--3528},
  year = {2026},
  doi = {10.1109/JIOT.2025.3634529}
}

@misc{zhang2026inorbitcomputingremotesensing,
  author = {Zhang, Yi and others},
  title = {{In-Orbit Computing for Remote Sensing: Task-Oriented Processing and Transmission}},
  howpublished = {arXiv:2610.30693},
  year = {2026},
  eprint = {2610.30693},
  archivePrefix = {arXiv},
  primaryClass = {eess.SP},
  url = {https://arxiv.org/abs/2610.30693},
  note = {{Accessed} on Dec. 16, 2026}
}

@inproceedings{bolya2023tome,
  author = {Bolya, Daniel and others},
  title = {{Token Merging: Your ViT But Faster}},
  booktitle = {Proc. Int. Conf. Learn. Represent. (ICLR)},
  year = {2023}
}

@inproceedings{bergner2025token,
  author = {Bergner, Benjamin and Lippert, Christoph and Mahendran, Aravindh},
  title = {{Token Cropr: Faster ViTs for Quite a Few Tasks}},
  booktitle = {Proc. IEEE/CVF Conf. Comput. Vis. Pattern Recognit. (CVPR)},
  pages = {9740--9750},
  year = {2025},
  doi = {10.1109/CVPR52734.2025.00910}
}

@article{lozano2025routing,
  author = {Lozano-Cuadra, Federico and others},
  title = {{Continual Deep Reinforcement Learning for Decentralized Satellite Routing}},
  journal = {IEEE Trans. Commun.},
  volume = {73},
  number = {10},
  pages = {8996--9012},
  year = {2025},
  doi = {10.1109/TCOMM.2025.3562522}
}

@article{ma2024leowild,
  author = {Ma, Sami and others},
  title = {{LEO Satellite Network Access in the Wild: Potentials, Experiences, and Challenges}},
  journal = {IEEE Netw.},
  volume = {38},
  number = {6},
  pages = {396--403},
  year = {2024},
  doi = {10.1109/MNET.2024.3391271}
}

@inproceedings{vanhasselt2016double,
  author = {van Hasselt, Hado and Guez, Arthur and Silver, David},
  title = {{Deep Reinforcement Learning with Double Q-Learning}},
  booktitle = {Proc. AAAI Conf. Artif. Intell.},
  volume = {30},
  number = {1},
  pages = {2094--2100},
  year = {2016},
  doi = {10.1609/aaai.v30i1.10295}
}

@inproceedings{christie2018functional,
  author = {Christie, Gordon and others},
  title = {{Functional Map of the World}},
  booktitle = {Proc. IEEE/CVF Conf. Comput. Vis. Pattern Recognit. (CVPR)},
  pages = {6172--6180},
  year = {2018},
  doi = {10.1109/CVPR.2018.00646}
}

@article{zheng2025edgellm,
  author = {Zheng, Yue and others},
  title = {{A Review on Edge Large Language Models: Design, Execution, and Applications}},
  journal = {ACM Comput. Surv.},
  volume = {57},
  number = {8},
  pages = {1--35},
  year = {2025},
  note = {Art. no. 209},
  doi = {10.1145/3719664}
}

@inproceedings{kwon2023pagedattention,
  author = {Kwon, Woosuk and others},
  title = {{Efficient Memory Management for Large Language Model Serving with PagedAttention}},
  booktitle = {Proc. 29th Symp. Oper. Syst. Princ. (SOSP)},
  pages = {611--626},
  year = {2023},
  doi = {10.1145/3600006.3613165}
}

@article{matthiesen2024satfl,
  author = {Matthiesen, Bho and others},
  title = {{Federated Learning in Satellite Constellations}},
  journal = {IEEE Netw.},
  volume = {38},
  number = {2},
  pages = {232--239},
  year = {2024},
  doi = {10.1109/MNET.132.2200504}
}

\end{document}